\documentclass[a4paper, 10pt]{article}
\pdfoutput=1 

\usepackage{tikz}

\usepackage[dvipsnames,svgnames,table]{xcolor} 
\usepackage{jcapmod}
\usepackage{verbatim}
\usepackage[T1]{fontenc} 
\usepackage[latin9]{inputenc}
\definecolor{lightgray}{gray}{0.9}
\definecolor{Amber}{rgb}{1.0, 0.75, 0.0}
\definecolor{blizzardblue}{rgb}{0.67, 0.9, 0.93}
\usepackage{float}
\usepackage{graphicx}
\usepackage{hyperref}
\usepackage{amsmath}
\usepackage{booktabs}
\usepackage{xcolor}
\usepackage{tcolorbox}
\usepackage{amssymb}
\usepackage{physics}
\usepackage{microtype}
\usepackage{etoc}
\usepackage[shortlabels]{enumitem}
\usepackage{cancel}
\usepackage{amsbsy}
\usepackage{color}
\usepackage[capitalise]{cleveref}
\usepackage{breakurl}
\usepackage{mathtools}
\usepackage{comment}
\usepackage{csquotes}
\usepackage{lmodern}
\usepackage{bm}
\usepackage{dsfont}
\usepackage{bbold}
\usepackage{bm}
\usepackage{empheq}
\usepackage{soul}
\usepackage{caption}
\usepackage{subcaption}
\usepackage[normalem]{ulem}
\usepackage[
    left=0.8in,
    right=0.8in,
    top=1in,
    bottom=1.2in,
    footskip=0.25in,
]{geometry}

\pdfpageheight\paperheight
\pdfpagewidth\paperwidth

\usepackage[dvipsnames, svgnames, table]{xcolor}
\usepackage{amsmath,amssymb}
\usepackage{graphicx}
\usepackage{bm}
\usepackage{dsfont}
\usepackage{physics}
\usepackage{etoc}
\usepackage{tcolorbox}
\usepackage{hyperref}
\usepackage[capitalise]{cleveref}
\definecolor{blizzardblue}{rgb}{0.67, 0.9, 0.93}

\makeatletter
\NewDocumentCommand{\mytilde}{O{1.1} O{0mu} O{0.175ex} m}{%
  \mathord{\mathpalette{\mytilde@{#1}{#2}{#3}}{#4}}}
\newcommand{\mytilde@}[5]{
  \ooalign{%
    \hfil$\m@th#4\mkern#2$%
    \raisebox{#3}{\scalebox{#1}[0.75]{$\m@th#4\widetilde{\vphantom{#5}\hphantom{s}}$}}%
    $\m@th#4\mkern-#2$\hfil\cr
    \hfil$\m@th#4#5$\hfil\cr}}
\makeatother

\newcommand{\tilder}{\mytilde[0.6][2mu][0.15ex]{r}}

\renewcommand*{\vec}[1]{\mathbf{#1}}
\newcommand*{\unitvec}[1]{\vec{\hat{#1}}}

\newcommand{\vtr}{\vec{\tilde{r}}}

\let\phi\varphi

\newcommand{\integers}{\mathbb{Z}}

\newcommand{\I}{\mathrm{i}}

\usepackage[table]{xcolor}

\allowdisplaybreaks

\makeatletter
\DeclareRobustCommand{\rcite}[1]{%
  \rcite@aux#1,\@nil{#1}%
}
\def\rcite@aux#1,#2\@nil#3{%
  \if\relax#2\relax
    Ref.~\cite{#3}%
  \else
    Refs.~\cite{#3}%
  \fi
}
\makeatother

\etocmulticolstyle[2]{\section*{\contentsname}}

\tcbuselibrary{breakable}
\newtcolorbox{experiment}[1][Experiment protocol]{%
  breakable, colback=blizzardblue!18, colframe=dullblue,
  coltitle=white, fonttitle=\bfseries\small, title={#1},
  boxrule=0.6pt, left=2.2mm, right=2.2mm, top=1.2mm, bottom=1.2mm,
  before skip=7pt, after skip=7pt}
\newcommand{\DKL}{D_{\mathrm{KL}}}            
\newcommand{\KL}[2]{\DKL\!\left(#1\,\|\,#2\right)}
\newcommand{\LR}{\Lambda}                      

\newcommand{\manM}{\mathcal{M}}
\newcommand{\manO}{\mathcal{O}}

\newcommand{\DKLboundnobound}{\ensuremath{\DKL(\textsc{boundary} \, || \, \textsc{no-boundary})}}

\title{Can we see the end-of-the-world?}

\author[a]{Vivian~Ford,}
\author[a]{Michael~Cogliano,}
\author[a]{Seth~Gratz,}
\author[b, a]{Amy~Lu,}
\author[a]{Arda~Oral,}
\author[c,a]{Ruofei~Ruan,}
\author[a]{Wanrou~Sun,}
\author[d,a]{Dorukan~Uyar,}
\author[a,e]{Yunjing~Wang,}
\author[a]{Eric~Yarnot,}
\author[a, f]{Deyan~P.~Mihaylov,}
\author[a, f]{Amirhossein~Samandar,}
\author[a]{Craig~J.~Copi,}
\author[a]{Glenn~D.~Starkman,}
\author[g, a]{Yashar~Akrami,}
\author[h]{Catherine~Petretti,}
\author[a]{Anna~Negro,}
\author[i]{Andrius~Tamosiunas}

\collaboration{COMPACT Collaboration}
\collaborationImg{\includegraphics[width = 0.2\textwidth]{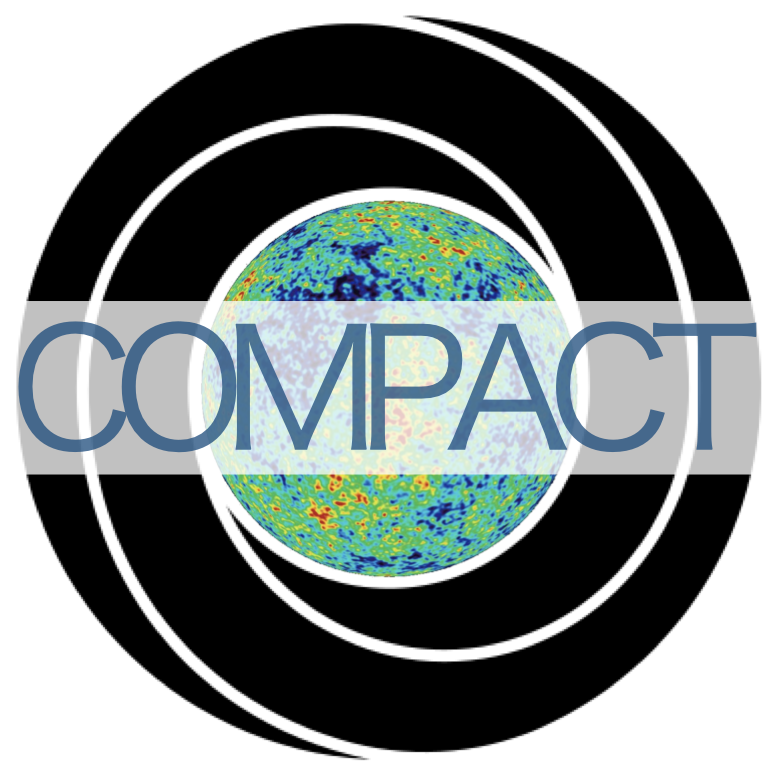}}
\affiliation[a]{CERCA, Department of Physics, Case Western Reserve University, 10900 Euclid Avenue, Cleveland, OH 44106, USA}
\affiliation[b]{Department of Physics, University of Toronto, 60 St. George St., Toronto, Canada M5S 1A7}
\affiliation[c]{Department of Physics, Colby College, 4000 Mayflower Hill Waterville, ME 04901}
\affiliation[d]{Bilkent University, Department of Physics 06800, \c{C}ankaya, T\"{u}rkiye}
\affiliation[e]{Department of Physics and Astronomy, Haverford College, 370 Lancaster Ave, Haverford, PA 19041, USA}
\affiliation[f]{Department of Astronomy, Faculty of Physics, Sofia University ``St Kliment Ohridski'', 5 James Bourchier Blvd, 1164 Sofia, Bulgaria}
\affiliation[g]{Instituto de F\'isica Te\'orica (IFT) UAM-CSIC, C/ Nicol\'as Cabrera 13-15, Campus de Cantoblanco UAM, 28049 Madrid, Spain}
\affiliation[h]{Harvard-Smithsonian Center for Astrophysics (CfA), 60 Garden St., Cambridge, MA 02138, USA}
\affiliation[i]{Institute of Theoretical Astrophysics, University of Oslo, P.O. Box 1029 Blindern, N-0315 Oslo, Norway}

\emailAdd{deyan.mihaylov@case.edu}
\emailAdd{amirhossein.samandar@case.edu}
\emailAdd{glenn.starkman@case.edu}

\date{\today}

\abstract{
Space may have an end. 
Boundaries on which space terminates, known as end-of-the-world branes, appear across fundamental physics, from bubbles of nothing to the Cobordism Conjecture. 
We ask how close such a boundary must be for us to detect it. 
We model these boundaries as static surfaces on which scalar curvature perturbations obey Dirichlet boundary conditions.
These perturbations form a Gaussian random field with a scale-invariant power spectrum. 
We assume that the field is the superposition of Laplacian eigenmodes with independent amplitudes.
An observer measures this field inside a finite subvolume---the observable Universe---that the brane sits outside of.
We compute analytically how the eigenmodes of the space with the boundary project onto the eigenmodes of the observable region, and then  find the covariance of the observed mode amplitudes.
We statistically compare an observable universe with a nearby boundary to one whose boundary is far away. 
We study flat, cylindrical and spherical boundaries. 
We find that the boundary is detectable only if it lies within about 2--4\% of the volume's diameter beyond its edge. 
We find that the curvature of the boundary does not significantly affect detectability.
An end of the world is therefore observable only if it lies within or just beyond the last-scattering surface of the cosmic microwave background.}


\begin{document}

\maketitle

\section{Introduction}
\label{sec:introduction}

Does the Universe have a boundary?

Friedmann--Lema{\^\i}tre--Robertson--Walker (FLRW) cosmology rests on the assumption that the local geometry, the metric, is homogeneous and isotropic, and that, on large scales,  space is a smooth manifold.
This allows for just three local geometries of space---Euclidean ($E^3$), isotropic positively curved  ($S^3$), and isotropic negatively curved  ($H^3$).

It has long been recognized, since before the invention of general relativity even \cite{Schwarzschild} (as translated in \cite{Schwarzschild_translated}), and more rigorously afterwards \cite{deSitter:1917zz}, that specifying the homogeneous metric does not determine the full geometry.
Each of these local geometries admits multiple topologies (18 in the Euclidean case, countably infinite in the case of  $S^3$, and uncountably infinite for $H^3$ \citep{frigerio2005countablegroupsmappingclass}). 
Longstanding efforts (e.g., among many, \cite{Lehoucq:1996qe, Cornish:1997hz, deOliveira-Costa:2003utu, Cornish:2003db, ShapiroKey:2006hm, Vaudrevange:2012da, Planck:2013okc, Planck:2015gmu})
to find evidence for such non-trivial topology  are ongoing \cite{COMPACT:2022gbl,COMPACT:2022nsu, COMPACT:2023rkp,COMPACT:2025adc,COMPACT:2026zbg,COMPACT:2026uzi,COMPACT:2026vdj,Negro:2026ooh,COMPACT:2024qni,COMPACT:2024dqe,COMPACT:2025tqc,COMPACT:2024cud}.

Throughout this campaign to detect the topology of the Universe, the assumption that space is a smooth 3-manifold has remained unquestioned.
This is surprising. 
We are certain that there are black holes, which, since they have angular momentum~\cite{Kerr:1963ud}, potentially harbor timelike singularities, contradicting the assumption of a smooth spatial manifold at all times.
More theoretically, in considering the potential existence of more than three space-like dimensions, it is very common to consider the possibility of timelike hypersurfaces in the 3+d+1-dimensional spacetime that impose boundary conditions on the geometry and on the fields of the spacetime.  
This includes some of the most-cited theoretical papers of all time, the Randall-Sundrum models \cite{Randall:1999ee,Randall:1999vf}, and other foundational works (e.g., \cite{Horava:1996ma}).

If such ``branes'' can exist in extra dimensions, why not in our own three dimensions of space?
Indeed, End-of-the-World (ETW) branes---boundaries to space---do have a firm place in theoretical fundamental physics~\cite{Antonini:2019qkt}.
Witten pointed out \cite{Witten:1981gj} that flat, empty, 4+1-dimensional space, with one of the spatial dimensions compactified to a circle, is unstable, and can decay to a bubble of nothing, at the boundary of which the compactified dimension shrinks down to a point. 
In the  Ho\v{r}ava-Witten model~\cite{Horava:1995qa,Horava:1996ma}, 11-dimensional spacetime could be bounded by two $(9+1)$-dimensional \cite{Horava:1996ma} boundaries that protrude into our space,
while the ``West Coast paper'' \cite{Penington:2019kki}(see also \cite{Almheiri:2019qdq}) used an ETW brane inside a black hole to calculate the Page Curve modeling the entanglement of quantum states inside and outside the black hole.
Most relevant to this work, the Cobordism Conjecture \cite{McNamara:2019rup,Buratti:2021yia,Buratti:2021fiv,Angius:2022aeq,Delgado:2023uqk,Muntz:2025ltu,Hassfeld:2024ake} implies that
every quantum gravity theory must admit defect boundaries where the universe simply terminates,
while \cite{Adams:2005rb}  provided a  microscopic picture of how a string vacuum actually dissolves into a ``Nothing phase,'' i.e., an ETW boundary.

Such ETW branes, however, should not be confused with a mere edge of space, at which physics would be ill-defined: geodesics would simply terminate there, and neither conservation laws nor the equivalence principle would be guaranteed to hold. An ETW brane is instead a dynamical object, with its own tension and equations of motion, that imposes consistent boundary conditions on the geometry and on all fields, so that the theory remains well-defined at the boundary~\cite{Karch:2000ct,Takayanagi:2011zk}.

It should also be noted that there are important theoretical considerations when it comes to studying ETW branes. 
In particular, in many models cosmic inflation is expected to push any pre-existing boundary far beyond the cosmological horizon. However, such a boundary can remain within observational reach if inflation lasted not much longer than the minimum number of $e$-folds required~\cite{Turner:1991dn, Avelino:2000dg, Hassfeld:2024ake}. Likewise, many of the known formation mechanisms produce dynamical, typically expanding (and often relativistic), rather than static branes. In this work, we choose to focus on a simplified treatment, with branes static in comoving coordinates, in order to isolate the observational effects of the existence of such a brane itself, before considering more complex, fully dynamical scenarios. Finally, a brane with non-zero tension would, analogously to domain walls~\cite{Zeldovich:1974uw}, gravitate and hence potentially leave additional imprints on the CMB~\cite{Jazayeri:2014nya,Aguirre:2009ug,Feeney:2010jj} and large-scale structure. We do not take this into account here, so our results should be regarded as conservative, idealized estimates of detectability.

Here, we begin to ask the question---how close do such ETW branes need to be for us to detect them?

The answer to this question will depend on the specific properties of the brane and the boundary conditions it imposes on any fields that we hope to use as observational probes of its presence.
It will also depend on the dynamics of the brane---is it static in comoving coordinates, static in physical coordinates, or neither?
Finally, it would seem likely that branes that are inside our past light cone out to the last scattering surface of (cosmic microwave background) photons would be more easily detected than branes that are outside, no matter what their properties.
We therefore choose to open this Pandora's box with a simple set of toy problems---imagine a surface outside our photon-last-scattering surface that imposes Dirichlet boundary conditions on the scalar curvature perturbations. 
The boundary surface would therefore change the eigenmodes (and eigenvalues) of the scalar Laplacian.

If detectable perturbations in our observable universe are predominantly sourced as superpositions of these eigenmodes with amplitudes that are Gaussian random statistically independent variables of zero mean, then how far outside the last scattering surface can such a boundary surface be and still be detectable?
We set out here to answer that question for a series of simple boundary surfaces that are static in comoving coordinates: an infinite flat boundary surface, an infinite cylindrical boundary surface with us on the interior, and a spherical boundary surface with us on the interior. 
We take the background local geometry to be Euclidean.
We will show generically that the boundary surface remains detectable for observers just slightly over a last-scattering surface radius away from the boundary surface, no matter its shape.

In \cref{sec:general}, we present the general problem of detecting a Dirichlet boundary surface
of unspecified shape outside a volume that can be probed by an observer. 
In \cref{sec:geometries}, we calculate the  analytic relationship between the modes on the manifold with a boundary and the modes that an observer in a sub-volume of the manifold can detect for a variety of boundary surface shapes.
In \cref{sec:results}, we present the numerical results for the detectability of these boundary surfaces expressed in terms of the Kullback-Leibler (KL) divergence between an observer near the boundary surface and an observer far from it.
We then draw our conclusion that Dirichlet boundary surfaces will remain detectable, at least in principle, even if they are just outside the visible portion of the universe, so long as we have a good theoretical understanding of their effect on the fluctuations underlying large scale structure, temperature anisotropies, and other cosmological observables.

\begin{figure}[t]
    \centering
    \includegraphics[scale=1]{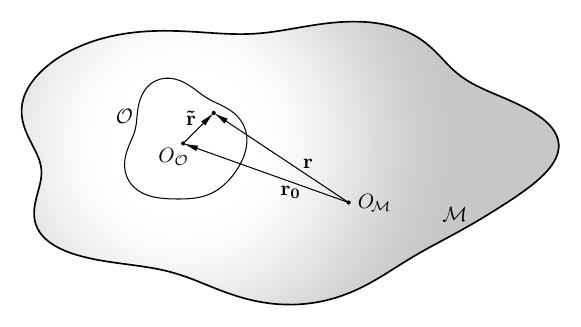}
    \caption{A physical point is at  $\vec{r}$ with respect to the origin of coordinates on the space $\mathcal{M}$ and at $\tilde{\mathbf{r}}$ with respect to the origin of coordinates on the observer volume $\mathcal{O}$. $\vec{r}=\tilde{\mathbf{r}}+\vec{r}_0$, where $\vec{r}_0$ is the position of the observer with respect to the origin of  coordinates on $\mathcal{M}$.  }
    \label{fig:coordinates}
\end{figure}

\section{General Considerations}
\label{sec:general}

For simplicity, we will take the space to be a compact finite (but very large volume) manifold $\mathcal{M}$ with a boundary $\partial\mathcal{M}$.
We will take $\mathcal{O}$ to be 
the  portion of $\mathcal{M}$ accessible to observation, and assume that the intersection of $\partial\mathcal{M}$ and $\mathcal{O}$ is empty.
In the real case, $\mathcal{O}$ would describe the geometry of a survey, but we will choose simple highly symmetric observer geometries.

On each choice of $\mathcal{M}$ there is a complete basis of orthonormal functions that are eigenfunctions of the scalar Laplacian  with  appropriate boundary conditions. 
We will take those boundary conditions to be Dirichlet, i.e. the functions vanish on $\partial\mathcal{M}$.
Given these boundary conditions, we can solve the eigenvalue and eigenfunction problem on $\mathcal{M}$
\begin{equation}
    \label{eqn:Helmholtz}
    \nabla^2\psi_{i_1i_2i_3}=-k^2_{i_1i_2i_3}\psi_{i_1i_2i_3}\,.
\end{equation}
Because we have chosen $\mathcal{M}$ to be finite-volume, the eigenvalues $-k^2_{i_1i_2i_3}$ are discrete.
We have chosen to index $-k^2$ and $\psi(x)$ with three discrete indices because, in a finite-volume three-dimensional manifold, this typically conforms to the  natural and traditional indexing choices. 

If we include all  $\psi_{i_1i_2i_3}$ that solve~\cref{eqn:Helmholtz}, 
then these form a complete basis on $\mathcal{M}$.
$\psi_{i_1i_2i_3}$ corresponding to different eigenvalues are automatically orthogonal
\begin{equation}
    \int_{\mathcal{M}} \dd[3]{x} \psi_{i_1i_2i_3}(x) \psi^*_{i'_1i'_2i'_3}(x) 
    \propto \delta_{k_{i_1i_2i_3} k_{i'_1i'_2i'_3}}
\end{equation}
Meanwhile, each of the eigensubpaces is finite-dimensional, i.e. there are only finitely many linearly independent $\psi_{i_1i_2i_3}$ with the same eigenvalue, so it is straightforward to orthonormalize them.

Similarly, on $\mathcal{O}$,
once we specify appropriate boundary conditions,\footnote{
It is not particularly important what boundary conditions we choose, so long as it results in a discrete orthogonal basis of eigenmodes.
We typically choose periodic boundary conditions if the shape of $\mathcal{O}$ allows it, because we find that they allow us to use fewer modes to accurately represent functions on $\mathcal{M}$ restricted to $\mathcal{O}$. 
Otherwise, we choose Dirichlet boundary conditions.
} we can solve the analogous eigenfunction problem
\begin{equation}
    \nabla^2\phi_{\tilde i_1\tilde i_2\tilde i_3}=-q^2_{\tilde i_1\tilde i_2\tilde i_3}\phi_{\tilde i_1\tilde i_2\tilde i_3}\,.
\end{equation}
Again, $\mathcal{O}$ has finite volume so the eigenspectrum of $-q^2_{\tilde i_1\tilde i_2\tilde i_3}$ is discrete but different than on $\mathcal{M}$.
 $\phi_{\tilde i_1\tilde i_2\tilde i_3}$ form a complete basis on $\mathcal{O}$. 
We will be attentive to using tilded indices and to using $q$ instead of $k$ for quantities on $\mathcal{O}$ to distinguish them  from  similar quantities on $\mathcal{M}$.

A function on the entire space (i.e.  $\mathcal{M}$), can be written as 
\begin{equation}
    \label{eqn:Fofr}
    F(\vec r)= \sum_{i_1i_2i_3}A_{i_1i_2i_3}\psi_{i_1i_2i_3}(\vec r)\,.
\end{equation}
The mode amplitudes $A_{i_1i_2i_3}$ are taken to be  zero-mean  statistically independent Gaussian random variables with variances that depend only on the associated eigenvalue:
\begin{equation}
    \langle A_{i_1 i_2 i_3} A^*_{i'_1 i'_2 i'_3}\rangle =\delta _{i_1 i'_1}\delta_{i_2 i'_2}\delta_{i_3
    i'_3} P(k_{i_1 i_2 i_3})\,.
\end{equation}

Similarly, for any function on $\mathcal{O}$, we can write
\begin{equation}
    f(\vtr) = \sum_{\tilde i_1' \tilde i_2' \tilde i_3'} a_{\tilde i_1' \tilde i_2' \tilde i_3'} \phi_{\tilde i_1' \tilde i_2' \tilde i_3'}(\vtr)\,.
\end{equation} 
As observers who have access to all of $\mathcal{O}$, we want to know what to expect for the statistical properties of $a_{\tilde i_1 \tilde i_2 \tilde i_3}$ given a theory for the statistical properties of $A_{i_1i_2i_3}$.
Therefore, for any $F(\vec r)$  given by~\cref{eqn:Fofr}, we want to find $a_{\tilde i_1 \tilde i_2 \tilde i_3}$.
We start by rewriting $F(\vec r)$ in terms of the observer's $\tilde{\mathbf{r}}$ coordinates by relating
\begin{equation}
    \vec r = \vec{\tilde r}+\vec{r_0}\,.
\end{equation}
Here $\vec{r_0}$ is the vector from $O_\mathcal{M}$, the origin of $\mathcal{M}$, to $O_\mathcal{O}$, that of $\mathcal{O}$; 
$\vec r$ is the vector between $O_\mathcal{M}$ and an arbitrary point, while $\vec{\tilde r}$ is the vector between $O_\mathcal{O}$ and the same arbitrary point as shown in 
\cref{fig:coordinates}.
\begin{figure}[t]
    \centering
    \begin{subfigure}[b]{0.48\textwidth}
        \centering
        \includegraphics[scale=1]{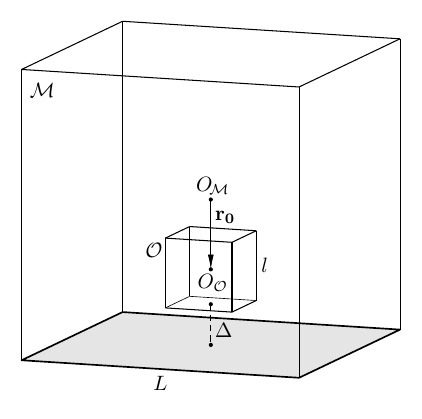}
        \caption{Cube in box}
        \label{fig:cube_in_cube}
    \end{subfigure}\hfill
    \begin{subfigure}[b]{0.48\textwidth}
        \centering
        \includegraphics[scale=1]{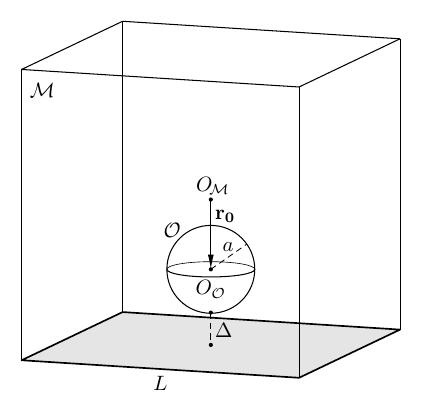}
        \caption{Ball in box}
        \label{fig:sphere_in_cube}
    \end{subfigure}
    \caption{Space $\mathcal{M}$ is a cube of size $L$ that has a Dirichlet boundary on one surface. An observer interior to the cube can observe the region $\mathcal{O}$.
    (a)~$\mathcal{O}$ is a cube of size $l$ whose center sits a distance $d=\Delta+l/2$ from the Dirichlet boundary.
    (b)~$\mathcal{O}$ is a ball of radius $a$ whose surface sits a distance $\Delta$ from the Dirichlet boundary.
    For convenience, Dirichlet boundary conditions are also imposed on the other faces of $\mathcal{M}$.}
    \label{fig:box_setups}
\end{figure}

If $f$ describes $F$ as seen by the observer in $\mathcal{O}$, then 
\begin{equation}
    \label{eq:observableobserved}
    f(\vec{\tilde r}) = F({\vec{\tilde r}}+\vec{r_0})\,.
\end{equation}
The coefficients $a_{\tilde i_1 \tilde i_2 \tilde i_3}$ can then be related to the 
$A_{i_1i_2i_3}$ by a linear transformation:
\begin{equation}
    a_{\tilde i_1 \tilde i_2 \tilde i_3} = \sum_{i_1i_2i_3}M_{\tilde i_1 \tilde i_2 \tilde i_3, i_1i_2i_3}A_{i_1i_2i_3}
\end{equation}
with  
\begin{equation}
   M_{\tilde i_1 \tilde i_2 \tilde i_3, i_1i_2i_3}(\vec{r}_0) \equiv\int_{\mathcal{O}} \dd\tilde V\phi^*_{\tilde i_1 \tilde i_2 \tilde i_3}(\vec{\tilde r}) \psi_{i_1i_2i_3}(\vec{\tilde r}+\vec{r_0})\,.
   \label{eqn:overlap_integral}
\end{equation}

We have explicitly displayed the $\vec{r}_0$ dependence of $M$ because it plays a
central role in our investigation. 
Since $\vec r_0$ is measured from the center of
$\mathcal{M}$, moving the observer towards $\partial\mathcal{M}$ increases $|\vec r_0|$.
We prefer to characterize the observer's position by the separation $\Delta$ between
$\partial\mathcal{O}$ and $\partial\mathcal{M}$.
The question we are
seeking to answer is how small $\Delta$ must be before we are likely to succeed in
detecting that Dirichlet boundary conditions have been imposed on $\partial\mathcal{M}$.

The (observable) $a_{\tilde i_1 \tilde i_2 \tilde i_3}$ are seen to be zero-mean Gaussian-random variables with a non-diagonal covariance matrix
\begin{equation}
    C_{\tilde i_1 \tilde i_2 \tilde i_3,\tilde i_1' \tilde i_2' \tilde i_3'} (\vec{r}_0)
        \equiv  \langle a_{\tilde i_1\tilde i_2\tilde i_3} a^*_{\tilde i_1'\tilde i_2'\tilde i_3'}\rangle 
    \label{eq:Cofr0general}
        = \sum_{i_1i_2i_3} P(k_{i_1i_2i_3})
        M_{\tilde i_1 \tilde i_2 \tilde i_3, i_1i_2i_3}
        M^{\dagger}_{ i_1i_2i_3, \tilde i'_1 \tilde i'_2 \tilde i'_3}\,,
\end{equation}  
where $P(k)$ is the power spectrum, and is taken to depend only on the magnitude of the eigenvalue of the associated mode on $\mathcal{M}$.
We have explicitly displayed the $\vec{r}_0$ dependence of $C$ in~\cref{eq:Cofr0general}, because it is this dependence that encodes the information about whether or not we can detect the Dirichlet boundary conditions on $\partial\mathcal{M}$.
However, we need a simple measure of that information.

Given a realization of the set of $\{A_{i_1i_2i_3}\}$  that determine a field $F$ on space (i.e. on $\mathcal{M}$), suppose that an observer measures $f$ on $\mathcal{O}$ and is therefore able to infer some finite set of $\vec{a}\equiv\{a_{\tilde i_1\tilde i_2\tilde i_3}\}$, which we will call ``the data.''  
We are interested in whether the data contain enough information to distinguish between these two models. Suppose that the model with probability density $P(\vec a)$, in which the field vanishes on a boundary surface of $\mathcal{M}$, is the true model, and that we approximate it with a model with probability density $Q(\vec a)$, in which no such boundary surface exists. Can the observer distinguish between these two models based on the available data?

Given two such models for the data, we define the log-likelihood ratio (LLR) as
\begin{equation}
    \LR(\vec a)\equiv\ln\frac{P(\vec a)}{Q(\vec a)}\,.
    \label{eq:LLRdef}
\end{equation}
Positive values of $\LR$ favor $P$ over $Q$, while negative
values favor $Q$. 
The Neyman--Pearson Lemma
\citep{NeymanPearson1933} states that the likelihood-ratio test is the most powerful test at a given significance level for this pair of hypotheses.  For these fully specified models, $\LR$ is also the log Bayes factor.

\begin{figure}[t]
    \centering
    \begin{minipage}[t]{0.48\textwidth}
        \centering
        \includegraphics[scale=1]{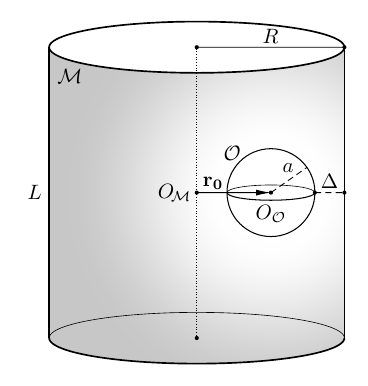}
        \caption{Space $\mathcal{M}$ has a cylindrical Dirichlet boundary of radius $R$ on which scalar curvature perturbations vanish.  An observer interior to the cylinder can observe the ball $\mathcal{O}$ of radius $a$. 
        The surface of the ball sits at a distance  $\Delta$ from the cylinder boundary.
        For convenience Dirichlet boundary conditions are also imposed on the endcaps at $z=\pm L/2$.}
        \label{fig:sphere_in_cylinder}
    \end{minipage}\hfill
    \begin{minipage}[t]{0.48\textwidth}
        \centering
        \includegraphics[scale=1]{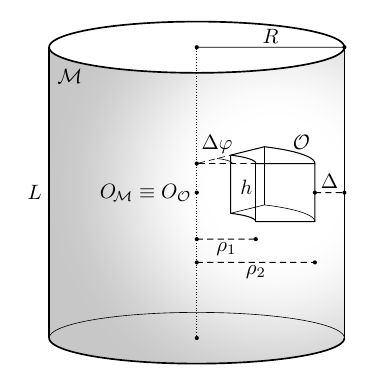}
        \caption{Space $\mathcal{M}$ has a cylindrical Dirichlet boundary of radius $R$ on which scalar curvature perturbations vanish.  An observer interior to the cylinder can observe the wedge-shaped annular region   $\mathcal{O}$ between $\rho=\rho_1$ and $\rho=\rho_2$, with  $-h/2\leq z \leq h/2$, and $-\Delta\theta/2\leq\phi\leq\Delta\theta/2$
        The outer surface of the wedge sits a distance  $\Delta$ from the cylinder boundary.
        For convenience Dirichlet boundary conditions are also imposed on the endcaps of $\mathcal{M}$ at $z=\pm L/2$.}
        \label{fig:wedge_in_cylinder}
    \end{minipage}
\end{figure}

Taking the expectation of \cref{eq:LLRdef} under either the $P$ or the $Q$ probability distribution, we obtain the  Kullback-Leibler (KL) divergences~\cite{Kullback:1951zyt,Kullback:1959},   information-theoretic measures of how much the probability distributions $P$ and $Q$ differ from one another:
\begin{equation}
\mathbb{E}_{P}[\LR]=\KL{P}{Q},
\qquad
\mathbb{E}_{Q}[\LR]=-\KL{Q}{P}.
\label{eq:kl_means}
\end{equation}
Thus, $\KL{P}{Q}$ is the expected value of the LLR when the data are drawn from $P$, while $-\KL{Q}{P}$ is the expectation of the same statistic when the data are drawn from $Q$. 
For two multivariate Gaussian distributions $N_1$ and $N_2$ with zero mean, covariance matrices $C_1$ and $C_2,$ and the same dimension $n$,
\begin{equation}
\KL{N_1}{N_2} = \frac{1}{2}\Bigg(\tr(C_{2}^{-1} C_{1}) - n  +\text{ln}\frac{\det\left(C_{2}\right)}{\det\left(C_{1}\right)}\Bigg) .
\end{equation}

A constant offset added to $F$ throughout $\mathcal{O}$ should not be included in the calculation of $\KL{N_1}{N_2}$ as it is equivalent to a change in one or more of the cosmological parameters.
The observable field is therefore $f-\bar f$, where
\begin{equation}
    \bar f\equiv V_{\mathcal{O}}^{-1}\int_{\mathcal{O}}\dd\tilde V \, f.
\end{equation}
Using the mode expansion, the mean can be written as
\begin{equation}
\bar f=\frac{1}{V_{\mathcal{O}}}\sum_{\tilde\imath}v_{\tilde\imath}\, a_{\tilde\imath},
\qquad
v_{\tilde\imath}\equiv\int_{\mathcal{O}}\dd\tilde V \, \phi_{\tilde\imath}(\vec{\tilde r}),
\label{eq:mean_vector}
\end{equation}
and thus corresponds to a single linear combination of the mode amplitudes. Accordingly, in both models, we retain only the $\tilde n-1$ combinations of $a_{\tilde\imath}$ orthogonal to $\vec v$ and compute the KL divergence from the covariance matrices of these projected amplitudes. This is equivalent to marginalizing over an unknown constant offset in $F$.
Removing the mean also removes the result's dependence on the overall size of $\mathcal{M}$. This is important because, for a scale-invariant spectrum, the mean is particularly sensitive to the size of the domain, being dominated by the longest-wavelength modes. In the periodic cube, this procedure simply removes the constant mode. In contrast, for the ball and the wedge, where none of the modes is individually constant, the mean receives contributions from a linear combination of several modes.

If we are able to calculate  $C(\vec{r}_0(\Delta))$ using~\cref{eq:Cofr0general}, then we can calculate 
\begin{equation}
    \KL{C(\vec{r}_0(\Delta))}{C(\vec{r}_0(\Delta\to\infty))}\,,
\end{equation}
our expected ability, using that data, to distinguish between the hypothesis that the universe has a (Dirichlet-type) boundary surface at a displacement $\vec{r}_0$ from us
and the hypothesis that any such boundary is far away.
There is no specific threshold in KL for establishing distinguishability of these two hypotheses \cite{COMPACT:2026nfm}, but it is a useful measure of that distinguishability.  

The reader may be concerned about the apparent assumption that an observer can measure data on a constant-time hypersurface, when, in practice, an observer mostly extracts data from the surface of their past light cone.
This approach is discussed in detail in \cite{COMPACT:2026nez}, where it is argued that the analysis of the constant-time hypersurface at the time of cosmic microwave background last scattering accurately captures  the information available in principle from measurements of the past light cone.

\begin{figure}[t]
    \centering
        \includegraphics[scale=1]{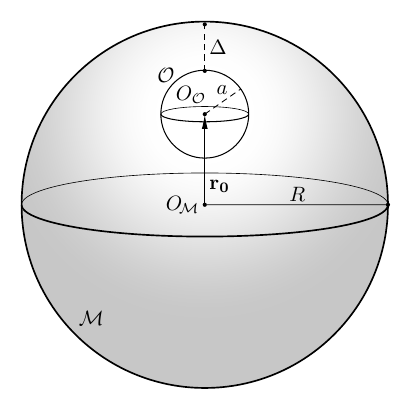}
        \caption{Space $\mathcal{M}$ is a sphere of radius $R$ that has a  Dirichlet boundary on its surface.  An observer interior to the sphere can observe the ball $\mathcal{O}$ of radius $a$. 
        The surface of the ball sits a distance $\Delta$ from the Dirichlet boundary.
        }
        \label{fig:sphere_in_sphere_inner_observer}
\end{figure}

Below, we will use this formalism to explore a number of simple boundary surface geometries and observer regions $\mathcal{O}$:
\begin{itemize}
    \item \textbf{An infinite flat boundary surface:} We explore this simplest boundary surface by considering for \(\manM\) a cubic box sufficiently large that it is only when the observer volume \(\manO\) is close to (at least) one of the faces that it can be distinguished from an infinite box.  We consider observers inside the box and compare an observer near the face to an observer at the center of the box.
    For simplicity, we  consider first a cubic observer region $\mathcal{O}$, shown in~\cref{fig:cube_in_cube} and then a more realistic observer ball, shown in~\cref{fig:sphere_in_cube}.
    \item \textbf{An infinite cylindrical boundary surface:} We consider an observer interior to the cylinder performing observations  over a ball $\mathcal{O}$, shown in~\cref{fig:sphere_in_cylinder}.  
    We compare an observer near the boundary of the cylinder to an observer at the center of the cylinder, for cylinder radii  that are large enough to do so.
    To explore the effects of survey geometries, we also consider an observer volume that is a wedge of a cylindrical annulus, shown in~\cref{fig:wedge_in_cylinder}.
     \item \textbf{A spherical boundary surface:} We consider an observer interior to the sphere performing observations over a ball $\mathcal{O}$, shown in~\cref{fig:sphere_in_sphere_inner_observer}.  
    We compare an observer near the boundary of the sphere to an observer at the center of the sphere, for sphere radii  that are large enough to do so.
\end{itemize}

For each of these geometries, we calculate $M_{\tilde i_1 \tilde i_2 \tilde i_3, i_1 i_2 i_3}$ analytically.
With the assumption of a scale-invariant~\cite{Harrison:1969fb,Zeldovich:1972zz} ($n_s=1$, close to the measured $n_s\simeq0.965$~\cite{Planck:2018vyg}) power-spectrum $P(k) \propto k^{-3}$, we are able to calculate the covariance matrices \(C(\vec{r}_0)\) numerically using~\cref{eq:Cofr0general}. 
We ensure that $M$ is calculated accurately by ensuring the ability to reproduce equation~\cref{eq:observableobserved} for simple example functions.
Finally, we can calculate the KL divergence between the model where a boundary surface exists close enough to be detected and the model where any boundary surface is very far away.
Since we are interested in the detectability of the boundary surface, we calculate \(\DKLboundnobound\), which characterizes the probability that we could detect a boundary surface when one is present; when it is small, the boundary is likely to be missed (a false negative).
We do this as a function of the distance $\Delta$ of the observer from the Dirichlet boundary surface  (and of the parameters describing the shape of the boundary surface).
Since this is a numerical calculation, we truncate the evalutation of ~\cref{eq:Cofr0general} in both the manifold eigenfunction indices $i_j$ and the observer-volume indices $\tilde{i}_j$ at finite values. 
We include enough modes of $\mathcal{M}$ for the result to converge, and enough modes of $\mathcal{O}$ for the truncated $D_{\rm KL}$ to be a realistic lower bound wherever $D_{\rm KL}\lesssim2$.

\subsection{Conventions}
\label{sec:conventions}
We make use of the following conventions across all the geometries.
\begin{itemize}
    \item \emph{Units.} The unit of length is the diameter of the last scattering surface of cosmic microwave background photons $d_{\mathrm{LSS}}\equiv1$. All lengths---$\Delta$, $L$, $l$, $R$, $\rho_{1,2}$, $h$---are quoted in this unit and all wavenumbers ($k$, $q$, $k_{\max}$, $q_{\max}$) in units of its inverse. Since the KL divergence depends only on ratios of lengths, a threshold $\Delta=0.05$ means 5\% of the diameter of the observable volume for every geometry.
    \item \emph{Positions.} The origin of $\mathcal{M}$ is the center of the cube or sphere, or, for the cylinder, the point on the axis ($\rho=0$) in the mid-plane $z=0$. 
    As shown in \cref{fig:coordinates}, a point has position $\vec r$ relative to the origin of $\mathcal{M}$ and $\vec{\tilde r}$ relative to the center of $\mathcal{O}$, with $\vec r=\vec r_0+\vec{\tilde r}$. We write $\Delta$ for the smallest distance between the boundary $\partial\mathcal{O}$ of $\mathcal{O}$ and $\partial\mathcal{M}$ of $\mathcal{M}$.
    \item \emph{Labels.} 
    Quantities on $\mathcal{M}$ are wavenumber $k$, normalization $N$, modes $\psi$, with unadorned indices when needed; 
    quantities on $\mathcal{O}$ are wavenumber $q$, normalization $\tilde N$, modes $\Phi$ or $\phi$, 
    carrying tilded index $\tilde\imath$ when needed. 
    The power spectrum on $\mathcal{M}$ is $\mathcal{P}(k)$.
    \item \emph{Plane waves and sinc.} Plane waves are $e^{+\I\vec K\cdot\vec x}$, with $K=|\vec K|$ and direction $\hat K=(\Theta_K,\Phi_K)$. We use $\mathrm{sinc}\,x\equiv\sin x/x$.
    \item \emph{Spherical harmonics.} $Y_{\ell m}$ are orthonormal and carry the Condon--Shortley phase:
    \begin{equation}
        Y_{\ell m}(\theta,\phi)=\alpha_{\ell m}P_\ell^{|m|}(\cos\theta)e^{\I m \phi},\qquad
        \alpha_{\ell m}=(-1)^{\frac{m+|m|}{2}}\sqrt{\frac{2\ell+1}{4\pi}\frac{(\ell-|m|)!}{(\ell+|m|)!}}\,,
        \label{eq:Ylm}
    \end{equation}
    with $P_\ell^{|m|}$ the associated Legendre function \emph{without} the Condon--Shortley phase. 
    Then $Y_{\ell, -m} = (-1)^{m} Y^{*}_{\ell m}$, and $Y_{\ell m} (\theta,0)$ is real. The Rayleigh expansion reads
    \begin{equation}
        e^{i\vec K\cdot\vec x}=4\pi\sum_{\ell=0}^\infty\sum_{m=-\ell}^{\ell} \I^\ell j_\ell(Kx)\,Y^*_{\ell m}(\hat K)\,Y_{\ell m}(\hat x)\,.
        \label{eq:rayleigh}
    \end{equation}
    \item \emph{Zeros.} $j_\ell(\beta_{\ell s})=0$ and $J_\nu(x_{\nu n})=0$, with $s,n=1,2,\ldots$ identify the zeroes $\beta_{\ell s}$ of the spherical Bessel functions $j_\ell$ and $x_{\nu n}$ of the ordinary Bessel functions  $J_\nu$.
    \item \emph{Eigenmodes of the one-dimensional Laplacian with Dirichlet boundary conditions.} On $|z|\le L/2$,
    \begin{equation}
        Z^{(L)}_n(z)=\sqrt{\frac{2}{L}}\,\sin\!\big[k_n(z+\frac L2)\big]
            =\frac{1}{2\I}\sqrt{\frac{2}{L}}\sum_{\sigma=\pm1}\sigma\,e^{i\sigma k_n(z+L/2)},
        \qquad k_n=\frac{n\pi}{L},\quad n\in\integers^{>0}.
        \label{eq:Zn}
    \end{equation}
    $Z^{(L)}_n$ equals $\pm\sqrt{2/L}\cos(k_nz)$ for odd $n$ and $\pm\sqrt{2/L}\sin(k_nz)$ for even $n$. 
    \item \emph{Ball as observer volume.} If $\mathcal{O}$ is a ball of radius $a$ with Dirichlet conditions at $\tilde r=a$, then the eigenmodes of the Laplacian on $\mathcal{O}$ are:
    \begin{equation}
        \Phi_{\tilde{\ell}\tilde{s}\tilde m}(\vec{\tilde r})=\tilde N_{\tilde{\ell}\tilde{s}}\,j_{\tilde{\ell}}(q_{\tilde{\ell}\tilde{s}}\tilde r)\,Y_{\tilde{\ell}\tilde m}(\tilde\theta,\tilde\phi),\qquad
        q_{\tilde{\ell}\tilde{s}}=\frac{\beta_{\tilde{\ell}\tilde{s}}}{a},\qquad
        \tilde N_{\tilde{\ell}\tilde{s}}=\frac{\sqrt2}{a^{3/2}\,|j_{\tilde{\ell}+1}(\beta_{\tilde{\ell}\tilde{s}})|}\,.
        \label{eq:ballbasis}
    \end{equation}
    Index order is always $(\tilde{\ell},\tilde{s},\tilde m)$, with $\tilde{\ell}\in\mathbb{Z}^{\geq 0}$, $\tilde{s}\in \mathbb{Z}^{>0}$ and $\tilde{m}=-\tilde{\ell},\cdots \tilde{\ell}$. 
     Cartesian coordinates on $\mathcal{O}$ can be defined by $(\tilde x, \tilde y, \tilde z)=(\tilde r \sin\tilde\theta\cos\tilde \phi,\tilde r \sin\tilde\theta\sin\tilde \phi, \tilde r \cos\tilde \theta)$.
   For this basis only the $\tilde\ell=0$ modes have a non-zero mean. With $\beta_{0\tilde s}=\tilde s\pi$,
    \begin{equation}
    v_{\tilde\ell\tilde s\tilde m}=\delta_{\tilde\ell0}\,\delta_{\tilde m0}\,\sqrt{4\pi}\,\tilde N_{0\tilde s}\,\frac{a^{2}j_{1}(q_{0\tilde s}a)}{q_{0\tilde s}}=\delta_{\tilde\ell0}\,\delta_{\tilde m0}\,\sqrt{8\pi}\,a^{3/2}\,\frac{(-1)^{\tilde s+1}}{\tilde s\pi}\,.
    \label{eq:ball_mean}
    \end{equation}
No single mode of the ball is constant, so the mean is a combination of all the $\tilde\ell=0$ modes and is removed with \cref{eq:mean_vector}. We do this for every observer ball below.
\end{itemize}

\section{Simple Boundary Geometries}
\label{sec:geometries}
We consider a variety of simple boundary shapes, and a variety of simple observable volumes near those boundaries.  
We ask how close does the edge of the observable volume need to be to the boundary in order for it to be detectable with an exhaustive survey of the accessible volume, and how much does that depend on the boundary shape or the shape of the survey.

\subsection{Flat boundary surface}

Ideally, we would study a semi-infinite space $\mathcal{M}$ with a boundary $\partial\mathcal{M}$ that is an infinite flat sheet. 
However, to simplify our calculations and to make all of our cases easily comparable, we insist on a finite volume for $\mathcal{M}$. 
We therefore take $\mathcal{M}$ to be a cubic box of size $L$ that is sufficiently large for an observer at the center of the box to be unable to detect the presence of the boundary.
In other words, when we calculate the KL divergence between an observer at the center of the cube of size $L$ (making observations over the cube or the balls $\mathcal{O}$ that we consider below) and an observer at the center of any larger cube, the KL divergence between those models is much less than unity.

We impose Dirichlet boundary conditions on all six faces of the cube, and take the origin of coordinates to be at the center of the cube.
Solving for the eigenmodes and normalizing over the box gives us the eigenfunctions
\begin{equation}
    \psi_{\vec{m}}({\vec r}) = \sqrt{\frac{8}{L^3}} \, \sin(k_x \left(x+\frac{L}{2}\right)) \sin(k_y \left(y+\frac{L}{2}\right)) \sin(k_z \left(z+\frac{L}{2}\right)) \,.
\end{equation}
To obey the Dirichlet boundary conditions, $\vec{m}=(m_x,m_y,m_z)$, with $m_i \in \integers^{>0}$ and $\vec{k_m} \equiv (k_x, k_y, k_z ) = (\pi/L)\vec{m}$.

\subsubsection{Cubic observer volume}

We first consider an observable cube $\mathcal{O}$ of side length $l\ll L$ with periodic boundary conditions.
The center of $\mathcal{O}$ is displaced by $\vec{r_0}=(r_{0x},r_{0y},r_{0z})$ from the center of $\mathcal{M}$, with $r_{0j}<(L-l)/2$.
Even though the field $F$ is real, we write the scalar-Laplacian eigenfunctions as complex exponentials
\begin{equation}
    \Phi_{\tilde{\vec{m}}}(\vec{\tilde r}) = \sqrt{\frac{1}{l^3}} e^{i{\mathbf{q}_{\tilde{\vec{m}}} \cdot{\vec{\tilde r}} }}\,,
\end{equation}
where 
$\vec{q}_{\tilde{\vec{m}}} 
    = ( q_x,q_y,q_z ) 
    = (2 \pi/l)\tilde{\vec{m}}$, where
   now $\tilde{\vec{m}}_i \in \integers$.
We exclude $\tilde{\vec{m}}=(0,0,0)$ since it represents an unmeasurable fluctuation of the mean.

The reality of the field will automatically be enforced through the basis-transformation matrix $M$.  
\begin{align}
    M_{\vec{\tilde m}, \vec{m}} 
        &= i\left(\frac{l}{2L}\right)^{\!\frac{3}{2}}\!\!\!\!\!\prod_{j=x,y,z}  \!\!
        \left\{ e^{ik_{j}({r_{0j}}+\frac{L}{2})}\mathrm{sinc}\left[\frac{(k_{j}-q_{j})l}{2}\right] - e^{-i k_{j}({r_{0j}}+\frac{L}{2})} \mathrm{sinc}\left[\frac{(k_{j} + q_{j})l}{2}\right] \right\} \,.
\end{align}

We consider two models. 
In both models, the cubic observer volume $\mathcal{O}$ is  aligned with the axes of the cubic space $\mathcal{M}$
and located on one of the coordinate axes.
In the first model, the face of $\mathcal{O}$ is close to the Dirichlet boundary surface of $\mathcal{M}$.
In the second model, which stands in for the absence of a boundary,  $\mathcal{O}$ is located at the center of $\mathcal{M}$. 
We choose the sidelength of $\mathcal{M}$ to be\footnote{
    What matters is the ratio of the size of $\mathcal{M}$ to $\mathcal{O}$.  We take the size of the observer ball used in \cref{subsubsec:sphereincube} to have  radius $a=1/2$, and quote all sizes in units of $2a$.}
$L=8$, i.e. large enough that it is not possible to detect the boundary of $\mathcal{M}$ from its center.

We calculate the KL divergence between these two models (for each $l$) under the assumption that our data is a realization of the model where the observer is ``near'' the boundary, i.e. \(\DKLboundnobound\). 
We have considered several possible side-lengths of $\mathcal{O}$: 
$l=1/\sqrt{3}$ (cube inscribed in a sphere of diameter $1$), 
$l=(\pi/6)^{1/3}$ (cube with volume
equal to the ball of diameter $1$), and $l=1$.
We find that the equal-volume cube gives  $D_{\mathrm{KL}}$ as a function of the distance from the center of the cube that is very similar to the ball at that same distance. 
We then vary the distance of $\mathcal{O}$ from $\mathcal{M}$ to determine how close the boundary must be for it to be detectable. 
In doing so, we consider only a finite range of $\tilde m _{\tilde{i}}$, increasing this range until the KL divergence no longer changes. 
Similarly, we consider only a finite range of $m_i$, but ensure that the value of the KL divergence has converged.

In \cref{fig:KLvsDelta}, we plot \(\DKLboundnobound\) as a function of the distance between the center of the cube and the Dirichlet boundary surface. 
To facilitate comparison with other results,  we use $\Delta$ for the horizontal axis. As everywhere, $\Delta$ is the gap between the face of $\mathcal{O}$ and the boundary.
We find that $KL>1$ for $\Delta\lesssim0.1$. 
In other words, the boundary surface is detectable even when it is outside the observable portion of our universe, but only when it is just slightly outside.  
We discuss this result further in \cref{sec:results}.

\subsubsection{Ball as observer volume}
\label{subsubsec:sphereincube}

We next take the observable region $\mathcal{O}$ to be a ball of radius $a$ centered at $\vec{r_0}=(r_{0x},r_{0y},r_{0z})$,
and use spherical coordinates $(\tilde{r},\tilde\theta,\tilde\phi)$ centered at $\vec{r_0}$ for  $\mathcal{O}$.
We impose Dirichlet boundary conditions at $\tilde{r}=a$.

The observer eigenfunctions are then $\Phi_{\tilde{\ell}, \tilde{s},  \tilde m}(\tilde r, \tilde \theta, \tilde \phi) $, as defined in~\cref{eq:ballbasis}.

Defining  
$\vec{k}_{\vec{m},\bm{\sigma}}\equiv 
(\sigma_xk_{m_x},\sigma_yk_{m_y}, \sigma_zk_{m_z})$, for $\sigma_j \in {\pm 1}$, we find
\begin{equation}
	\boxed{\;
		M_{\tilde{\ell}\tilde{s}\tilde m,\vec m}(\vec r_0)
        =i^{\tilde{\ell}+1}\pi\sqrt{\frac{2}{L^3}}\;
        \tilde N_{\tilde{\ell}\tilde{s}}\,
        I_{\tilde{\ell}\tilde{s}}(k_{\vec m})
		\sum_{\sigma_i\in\{\pm1\}^3}\sigma_x\sigma_y\sigma_z\;
        e^{i\vec{k}_{\vec{m},\bm{\sigma}}\cdot\left(\vec r_0+\frac L2\vec{I} \right)}\;Y^*_{\tilde{\ell}\tilde m}(\Theta_{\vec{m},\bm{\sigma}},\Phi_{\vec{m},\bm{\sigma}})\;}
	\label{eq:sphere_inside_cube_M}
\end{equation}
with 
    $\vec{I} \equiv (1, 1, 1)$,
    $\Theta_{\vec{m},\bm{\sigma}} \equiv \text{arccos}({\sigma_z k_{m_z}}/{k_{\vec m}})$, 
    $\Phi_{\vec{m},\bm{\sigma}}
        \equiv\arctan\left(\sigma_y k_{m_y} / (\sigma_x k_{m_x})\right)$ 
    (taken in the quadrant of $\sigma_x k_{m_x}$ and $\sigma_y k_{m_y}$),   
and 
\begin{equation}
I_{\tilde{\ell}\tilde{s}}(k_{\vec m})
\equiv\int_{0}^{a} \tilde{r}^{\,2}\,d\tilde{r}\,
        j_{\tilde{\ell}}\left(q_{\tilde{\ell}\tilde{s}}\tilde{r}\right)
        j_{\tilde{\ell}}\left(k_{\vec m}\tilde{r}\right)
    =
    \begin{dcases}
    \frac{a^2 q_{\tilde{\ell}\tilde{s}   } j_{\tilde{\ell}}(k_{\vec m}a)  j_{\tilde{\ell}+1 }(q_{\tilde{\ell} \tilde{s}}a)}{q_{\tilde{\ell} \tilde{s}}^2 - k_{\vec m}^2}\,, & \text{for} \ k_{\vec m} \neq q_{\tilde{\ell} \tilde{s}}\, ~~\mathrm{and}\\
    \frac{a^3}{2}j_{\tilde{\ell} +1}( q_{\tilde{\ell}\tilde{s}}a)^2\,,&  \text{for} \ k_{\vec m} =  q_{\tilde{\ell} \tilde{s}}\,. \\
    \end{dcases}
    \label{eq:radial-overlap-definition}
\end{equation}

We again consider two models. 
In the first, the ball $\mathcal{O}$ is centered on one of the coordinate axes and the surface of $\mathcal{O}$ is close to the Dirichlet boundary surface of $\mathcal{M}$.
In the second model, which stands in for the absence of a boundary,  $\mathcal{O}$ is located at the center of $\mathcal{M}$. 
We choose $\mathcal{M}$  to be large enough ($L=8$) that it is not possible to detect the boundary of $\mathcal{M}$ from its center.
We calculate the KL divergence between these two models under the assumption that our data is a realization of the model where the observer is ``near'' the boundary, i.e. \(\DKLboundnobound\).
We vary the distance of $\mathcal{O}$ from $\mathcal{M}$ to determine how close it has to be for the boundary to be detectable. 
In doing so, we consider, of course, only a finite range of $\tilde{q}$, but we increase this range until the KL divergence becomes negligible. 
Similarly, we consider only a finite range of $m_i$, but again ensure that the value of the  KL divergence has converged.

In Figure \ref{fig:KLvsDelta}, we plot \(\DKLboundnobound\)  as a function of the separation $\Delta$ between the edge of the observer ball and the Dirichlet boundary surface. 
We find that $KL>1$ for $\Delta\lesssim0.023$.  
In other words, the boundary surface is detectable only when it is just slightly outside the observable volume. We discuss further in \cref{sec:results}.

\subsection{Cylindrical Boundary Surface}
\label{sec:cylinder}

We next  explore the possibility that curving the boundary surface affects its detectability.  
We therefore consider a cylinder of radius $R$ centered on the $z$ axis.
We work in cylindrical coordinates $(\rho,\phi,z)$.
For the interior of the cylinder to have finite volume, we limit its extent in $z$ to $-L/2\leq z \leq L/2$.  
We impose Dirichlet boundary conditions on the $\rho=R$ surface and on the  boundaries at $z=\pm L/2$:
\begin{equation}
    F(R,\phi,z) = 0 = F(\rho,\phi,-L/2)=F(\rho,\phi,+L/2)\,.
\end{equation}
The scalar Laplacian eigenmodes are then
\begin{equation}
    \psi_{m n m_z}(\rho, \phi, z)=N_{mn}J_{|m|}(k_{\perp |m|n}\rho)e^{im\phi}
    \begin{dcases}
        \sin(k_{m_z} z)\,, \quad & m\in\integers\,,~ n\in\integers^{>0}, ~m_z\in\integers^{>0}, ~m_z ~\mathrm{even},\\
        \cos(k_{m_z} z)\,, \quad & m\in\integers\,,~ n\in\integers^{>0}\,, ~m_z\in\integers^{>0}\,, ~m_z ~\mathrm{odd}\,,\\
    \end{dcases}
\end{equation}
where $k_{m_z}=\frac{m_z\pi}{L}$ 
 and $k_{\perp |m|n}R = x_{|m|,n}$ \,.
\begin{equation}
    N_{m n} = \frac{1}{R \vert J_{|m|+1}  (k_{\perp|m|n}R)\vert}
    \sqrt{\frac{2}{\pi L}}
\end{equation}
normalizes $\psi_{mn m_z}$, so that $\int_{\mathcal{M}}\vert\psi_{mn m_z}\vert^2 \rho \, \dd\rho \, \dd\phi \, \dd z = 1$.

\subsubsection{Ball as observer volume}
We again consider the observer volume $\mathcal{O}$ to be a ball of radius $a$, centered at $\vec{r_0}=(\rho_0,\phi_0,z_0)$, relative to the origin of the cylinder. 
Since we are interested in the proximity of the observer sphere to the curved walls of the cylinder, not to its flat endcaps at $z=\pm L/2$, we can take $z_0=0$.
Similarly, we can freely take $\phi_0=0$.
The coordinates $(\rho,\phi,z)$ of a point inside the cylinder can be written in terms of the observer's spherical coordinates 
\begin{equation}
    \left(\rho e^{i\phi},~ z \right)
        = \left(
            \rho_0 +  \tilde{r}\sin\tilde\theta e^{i\tilde\phi},~         
            \tilde{r}\cos\tilde\theta
            \right)\,.
    \label{eq:cylinder-coordinate-relation} 
\end{equation}
By Graf's addition theorem~\cite{graf1893ueber} 
\begin{equation}
    J_{|m|}(k_{\perp |m|n}\rho)e^{im\phi}
    =
    (-1)^{\frac{m-\vert m\vert}{2}}
    \sum_{p=-\infty}^{\infty}  
J_{m-p}(k_{\perp |m|n}\rho_0)
J_p(k_{\perp |m|n}\tilde\rho)e^{ip\tilde\phi}
\label{eq:appendix-graf-cylinder}\,,
\end{equation} 
with $\tilde\rho=\tilder\sin\tilde\theta$.
Thus
\begin{equation}
    \psi_{mn m_z}(\mathbf{r}_0+\tilde{\mathbf r})
        =
    N_{mn} 
    (-1)^{\frac{m-\vert m\vert}{2}}
    \sum_{p=-\infty}^{\infty} 
    J_{m-p}(k_{\perp |m|n}\rho_0)
    J_p(k_{\perp |m|n}\tilde\rho)e^{ip\tilde\phi}
    \begin{dcases}
        \sin\left(k_{m_z}\tilde r\cos\tilde\theta\right),
        & m_z>0 ~\mathrm{even} ,\\
        \cos\left(k_{m_z}\tilde r\cos\tilde\theta\right) ,  
        & m_z>0 ~\mathrm{odd} .\\
    \end{dcases}
\label{eq:translated-cylinder-mode}
\end{equation}

We want to calculate the overlap integral~\cref{eqn:overlap_integral} between $\psi_{mn m_z}(\mathbf{r}_0+\tilde{\mathbf r})$ and 
$\Phi_{\tilde{\ell}, \tilde{s},  \tilde m}(\tilde r, \tilde \theta, \tilde \phi)$,
which is still given by ~\cref{eq:ballbasis}.
The $\tilde \phi$ integral is simply
\begin{equation}\nonumber
    \int_0^{2\pi}\dd\tilde\phi\,
    e^{i(p-\tilde m )\tilde\phi}
    =
    2\pi\delta_{p\tilde m }\,,
\end{equation}
so
\begin{equation}
M_{\tilde{\ell} \tilde{s} \tilde m,mn m_z } = 
        \begin{dcases}
            \frac{1}{2i}\left(M_{\tilde{\ell} \tilde{s} \tilde m,mn m_z +} - M_{\tilde{\ell} \tilde{s} \tilde m,mn m_z -}\right)\,,
            & m_z>0 ~\mathrm{even} ,\\
            \frac{1}{2}\left(M_{\tilde{\ell} \tilde{s} \tilde m,mn m_z +} + M_{\tilde{\ell} \tilde{s} \tilde m,mn m_z -}\right)\,, & m_z>0 ~\mathrm{odd}\,,\\
        \end{dcases}
\end{equation}
with 
\begin{align}
    M_{\tilde{\ell} \tilde{s} \tilde m,mn m_z \sigma_z} 
        \equiv &~ 2\pi \tilde N_{\tilde{\ell} \tilde{s}}
            \alpha_{\tilde{\ell} \tilde m } N_{mn}   (-1)^{\frac{m-\vert m\vert}{2}}
           J_{m-\tilde m}(k_{\perp |m|n}\rho_0) \\ \nonumber
            &\times~\int_0^a \tilde r^2 \dd\tilde{r}~
                j_{\tilde{\ell}}\left( q_{\tilde{\ell}\tilde{s}}\tilde{r}\right) 
        \int_{-1}^1 \dd\cos\tilde \theta 
            P_{\tilde{\ell}}^{|\tilde m|}(\cos\tilde\theta)
            J_{\tilde m}(k_{\perp |m|n}\tilde r \text{sin}\tilde\theta)
            e^{i \sigma_z k_{m_z}\tilde r\cos\tilde\theta } \,.
\end{align}
The displacement
dependence is  contained entirely in $J_{m-\tilde m}(k_{\perp |m|n}\rho_0)$.

Using the Jacobi-Anger expansion
\begin{align}
    J_{\tilde m}
    \!\left(
        k_{\perp |m|n}\tilde{r}\sin\tilde\theta
    \right)
    e^{i \sigma_z k_{m_z} \tilde{r}\cos\tilde\theta}
    &=
    \frac{i^{-\tilde m}}{2\pi}\int_{0}^{2\pi} d\psi\,
            e^{i\tilde m\psi}
            e^{ i \vec{K}_{|m|n m_z \sigma_z}\cdot \tilder_* } \,,
    \label{eq:jacobi-anger-integral}
\end{align}
where
\begin{align}
    \vec{\tilder}_* &\equiv 
        \tilder \left( 
            \sin\tilde\theta,0,\cos\tilde\theta
                \right)\, \\       
    \vec{K}_{|m|n m_z \sigma_z} &\equiv 
        K_{|m|n m_z } 
        \left( 
            \sin\Theta_{|m|n m_z \sigma_z}\cos\psi,  
            \sin\Theta_{|m|n m_z  \sigma_z}\sin\psi,  
            \cos\Theta_{|m|n m_z  \sigma_z}
        \right)\,,\\
\intertext{with}
    K_{|m|n m_z } &\equiv 
        \left[k_{\perp|m|n}^2 + k_{m_z}^2\right]^{1/2}\,, \quad
    \cos\Theta_{|m|n m_z \sigma_z } \equiv \frac{\sigma_z k_{m_z}}{K_{|m|n m_z }} \,, \quad\mathrm{and}\quad
	\sin\Theta_{|m|n m_z \sigma_z } = \frac{k_{\perp|m|n}}{K_{|m|n m_z }}\,.  
\end{align}

Using the  Rayleigh expansion,
\begin{align}
    \label{eq:Msphereincylinderafter Raleigh}
    M_{\tilde{\ell} \tilde{s} \tilde m,mn m_z \sigma_z} 
        &= i^{-\tilde m} \tilde N_{\tilde{\ell} \tilde{s}}
            \alpha_{\tilde{\ell} \tilde m } N_{mn}  (-1)^{\frac{m-\vert m\vert}{2}}
           J_{m-\tilde m}(k_{\perp |m|n}\rho_0) 
           \int_0^a \tilde r^2 \dd\tilde{r}~
                j_{\tilde{\ell}}\left( q_{\tilde{\ell}\tilde{s}}\tilde{r}\right) 
                 \int_{-1}^1 \dd\cos\tilde \theta 
            P_{\tilde{\ell}}^{|\tilde m|}(\cos\tilde\theta)
            \\ \nonumber
            &\times~
            \int_{0}^{2\pi} d\psi\,
            4\pi \sum_{L=0}^\infty i^L \sum_{M=-L}^L 
                j_L(K_{|m|n m_z} \tilde r)
                Y_{LM}^*(\Theta_{|m|n m_z  \sigma_z},\psi)
                Y_{LM}(\tilde\theta,0)
                e^{i\tilde m\psi}\,.
\end{align}
The $\psi$ integral straightforwardly gives  $2\pi\delta_{M\tilde{m}}$,
while an orthogonality relation for  
associated Legendre polynomials 

collapses the sum over $L$ 
in~\cref{eq:Msphereincylinderafter Raleigh} to just the $L=\tilde{\ell}$ term: 
\begin{align}
    M_{\tilde{\ell} \tilde{s} \tilde m,mn m_z \sigma_z} 
    &= 4\pi \, i^{\tilde{\ell}-\tilde m}   (-1)^{\frac{m-\vert m\vert}{2}}
        \tilde N_{\tilde{\ell} \tilde{s}} 
            N_{mn}
           J_{m-\tilde m}(k_{\perp |m|n}\rho_0)  
            Y_{\tilde{\ell}\tilde{m}}(\Theta_{|m|n m_z  \sigma_z},0)     
            I_{\tilde{\ell}\tilde{s}}(K_{|m|nm_z}) 
\end{align}

We calculate the KL divergence between two models:
a potentially detectable boundary model with  $\partial\mathcal{O}$ a distance $\Delta$ from the cylinder wall at $\rho=R=2$, i.e., with $\rho_0=R-a-\Delta$;
and a stand-in for the space without boundary with $\mathcal{O}$ on the cylinder axis, i.e. taking $\rho_0=0$.
We have checked that $R$ is large enough for this to be the appropriate comparison.

In figure \ref{fig:KLvsDelta}, we again plot \(\DKLboundnobound\)  as a function of  $\Delta$. 
We find that $KL>1$ for $\Delta\lesssim0.03$.
In other words, despite the curvature of the boundary surface, the surface is detectable only when it is just slightly outside the observable volume. 
We discuss further in \cref{sec:results}.

\subsubsection{Cylindrical Wedge observer volume}

To test the sensitivity of these results to the shape of the survey volume, we consider an alternative observer volume $\mathcal{O}$:
an annular-cylindrical wedge with 
$-\frac{h}{2}\leq z\leq\frac{h}{2}$,
$\rho_1\leq\rho\leq\rho_2$, and
$-\frac{\Delta\theta}{2}\leq\theta\leq\frac{\Delta\theta}{2}$ 
(with $\Delta \theta= \text{arccos}\left(1-\frac{\rho_2^2}{2\rho_1^2}\right)$. 
We impose periodic boundary conditions in $\theta$, and Dirichlet boundary conditions in $z$ and $\rho$.

We again calculate the KL divergence between two models.
Our first is, as usual,
a potentially detectable boundary model for $\mathcal{M}$, with the cylindrical boundary at  $\rho=R=2+\Delta$ and  the outer boundary $\partial\mathcal{O}$ of the observer wedge at a distance $\Delta$ from the cylinder wall, i.e.,  $\rho_1=1$ and  $\rho_2=2$.
Our  stand-in for the covering space has the boundary surface at $\rho=R=8$ while  keeping $\rho_1=1$ and $\rho_2=2$.
As for every observer volume, we project out the mean, \cref{eq:mean_vector}, with $v_{\tilde\imath}$ evaluated for the wedge eigenfunctions.
In Figure~\ref{fig:KLvsDelta}, we again plot \(\DKLboundnobound\)  as a function of the separation $\Delta$ between the boundary of the observer volume and the Dirichlet boundary surface. 
We find that $D_{\rm KL}>1$ for $\Delta\lesssim0.10$, about four times the distance found for the ball in the same cylinder; we discuss the origin of this difference in \cref{sec:results}.

\subsection{Spherical Boundary Surface}
Finally, let $\mathcal{M}$ be a sphere of radius $R$ centered at the origin and Dirichlet boundary conditions on $r=R$.
Then
\begin{equation}
    \psi_{\ell ms}(\vec{r})
	= N_{\ell s}j_\ell(k_{\ell s}r)Y_{\ell m}(\hat r),
\end{equation}
with $k_{\ell s} = \beta_{\ell s}/R$ and
$N_{\ell s} = \sqrt{2}R^{-3/2}/|j_{\ell + 1}(\beta_{\ell s})|$.

\subsubsection{Ball as observer volume}
We again consider the observer volume $\mathcal{O}$ to be a ball of radius $a$, whose center is at $\vec{r_0}=(r_0,\theta_0,\phi_0)$, relative to the origin of $\mathcal{M}$.
Without any loss of generality, 
we can take $\vec{r_0}=(r_0,0,0)$---i.e. displaced along the $\hat{z}$ axis.

Points in $\mathcal{O}$ are described by $\vec{r}=\vec{r_0}+\tilde{\vec{r}}$, where  
$r_0+a\leq R$. 
Imposing Dirichlet boundary conditions on $\partial\mathcal{O}$, the normalized eigenfunctions on $\mathcal{O}$ are 
$\Phi_{\tilde{\ell}\tilde{s}\tilde m}(\vec{\tilde r})=\tilde N_{\tilde{\ell}\tilde{s}}j_{\tilde{\ell}}(q_{\tilde{\ell}\tilde{s}}\tilde r)Y_{\tilde{\ell}\tilde m}(\hat{\tilde r})$ 
of \cref{eq:ballbasis}, with 
$\tilde N_{\tilde{\ell}\tilde{s}} = \sqrt{2} {a^{-3/2}/|j_{\tilde{\ell}+1}(\beta_{\tilde{\ell} \tilde{s}})|}$  and $q_{\tilde{\ell} \tilde{s}}=\beta_{\tilde{\ell}\tilde{s}}/a$.

To evaluate the overlap integral for $M$, we re-expand $\psi_{\ell ms}$ about $\vec{r_0}$. Writing $j_\ell(kr)Y_{\ell m}(\unitvec{r})$ as an angular average of plane waves through the Rayleigh expansion, factorizing $e^{i\vec{k}\cdot(\vec{r_0}+\vec{\tilde r})}$, and expanding each factor again, gives the translation formula for a regular spherical wave,
with $\mathcal{G}^{\ell m}_{\ell'm',\lambda\mu}=\int \dd\Omega\,Y_{\ell m}\,Y^{*}_{\ell'm'}\,Y^{*}_{\lambda\mu}$.
Orthonormality of $Y_{\tilde{\ell}\tilde m}$ on $\mathcal{O}$ selects $\ell'=\tilde{\ell}$ and $m'=\tilde m$, and the Gaunt selection rules fix $\mu=m-\tilde m$ and restricts $\lambda$ to a finite range.

The transformation matrix 
\begin{align}\label{eq:sis-matrix}
    M_{\tilde{\ell} \tilde{s} \tilde m ,\ell s m} &=  
        4\pi \tilde N_{\tilde{\ell} \tilde{s}}N_{\ell s}
        I_{\tilde{\ell} \tilde{s}}(k_{\ell s}) 
            \sum_{\substack{\lambda=\lambda_{\min}\\\ell+\tilde{\ell}+\lambda\ \mathrm{even}}}^{\ell +\tilde{\ell}} 
        \!\!\!\!\!\!\!\!i^{\tilde{\ell} + \lambda -\ell}
        j_{\lambda}(k_{\ell s}r_0)
        Y_{\lambda,m-\tilde m}(\unitvec{r}_0) 
        \mathcal{G}^{\ell m}_{\tilde{\ell}\tilde m,\lambda,m-\tilde m}\,,
\end{align}
where 
$I_{\tilde{\ell} \tilde{s}}(k_{\ell s})$ is the radial overlap integral defined in~\cref{eq:radial-overlap-definition},
$\lambda_{\min}=\max\bigl(|\ell-\tilde{\ell}|,|m-\tilde m|\bigr)$, and 
$\mathcal{G}$ are the Gaunt coefficients: 
\begin{align}
\mathcal{G}^{\ell m}_{\tilde{\ell}\tilde m,\lambda,m-\tilde m}
={}&(-1)^m
\sqrt{\frac{(2\ell+1)(2\tilde{\ell}+1)(2\lambda+1)}{4\pi}}
\begin{pmatrix}
\ell&\tilde{\ell}&\lambda\\
0&0&0
\end{pmatrix}
\begin{pmatrix}
\ell&\tilde{\ell}&\lambda\\
m&~-\tilde m&~~\tilde m-m
\end{pmatrix}.
\end{align}
Because $\ell+\tilde{\ell}+\lambda$ is even, every phase $i^{\tilde{\ell}+\lambda-\ell}$ in \cref{eq:sis-matrix} is real.

We calculate the KL divergence between two models:
a potentially detectable boundary model with  $\partial\mathcal{O}$ a distance $\Delta$ from the spherical wall at $r=R$,
and a stand-in for the covering space with 
$\mathcal{O}$ at the center of $\mathcal{M}$.
In figure \ref{fig:KLvsDelta}, we again plot \(\DKLboundnobound\)  as a function of the separation $\Delta$ between the boundary of the observer volume and the Dirichlet boundary surface. 
We find that $KL>1$ for $\Delta\lesssim0.036$.  
In other words, despite the curvature of the boundary surface, the surface is detectable only when it is just slightly outside the observable volume. 
We discuss further in \cref{sec:results}.

 \subsection{Numerical setup} 
 \label{sec:numerics}

We list the parameters for all cases in \cref{tab:setup}. Every observer volume has the same volume, $\pi/6$, as a ball of diameter $d_{\rm LSS}=1$. We use a power spectrum $\mathcal{P}(k)\propto k^{-3}$ and project out the mean of the field over $\mathcal{O}$ (\cref{eq:mean_vector}). We retain the modes of $\mathcal{M}$ with $k<k_{\max}$ and those of $\mathcal{O}$ with $q<q_{\max}$.

The KL divergence converges with respect to $k_{\max}$, with $k_{\max}\geq1.17 q_{\max}$ ensuring changes of less than $0.2\%$. However, it does not converge with respect to $q_{\max}$. Since discarding observer modes amounts to discarding data, the truncated $D_{\rm KL}$ provides a lower bound on its converged value. It continues to increase approximately as $1/q_{\max}$, or somewhat more slowly, so the extrapolation described below may still underestimate the converged value. For example, for the ball-in-sphere case at $\Delta=0.035$, $D_{\rm KL}$ increases from 0.75 to 0.86, 0.95, 0.99 and 1.04 as $q_{\max}$ increases from 140 to 200, 280, 350 and 450, respectively. We therefore show $D_{\rm KL}$ over the full range of $\Delta$ at the largest $q_{\max}$ computed there, together with additional runs at higher $q_{\max}$ near $D_{\rm KL}=1$ (\cref{tab:setup}). The distance $\Delta_1$ at which $D_{\rm KL}=1$, read from these highest-resolution runs, is a lower bound on its converged value. We also show in \cref{fig:KLvsDelta} an extrapolation to $q_{\max}\to\infty$, using $D_{\rm KL}(q_{\max})=D_\infty-c/q_{\max}$ fitted to the two largest $q_{\max}$ values.

For every no-boundary model, we verified that enlarging $\mathcal{M}$ ($L\to2L$, $R\to2R$, or the cylinder length from 8 to 16) changes $D_{\rm KL}$ by at most $2.3\times10^{-3}$. We also verified every $\mathcal{M}$ against direct quadrature of \cref{eqn:overlap_integral}.

 \begin{table}[t]
\centering\small
\begin{tabular}{@{}lllccc@{}}
\toprule
 & \multicolumn{2}{c}{Geometry} & \multicolumn{3}{c}{Truncation} \\
\cmidrule(lr){2-3}\cmidrule(l){4-6}
Boundary & $\mathcal{M}$ & $\mathcal{O}$ & $q_{\max}$ & $k_{\max}/q_{\max}$ & $\tilde n$ \\
\midrule
Flat        & cube, $L=8$               & cube, $l\simeq0.806$ & 160 & 1.3      & $3.6\times10^{4}$ \\
            & cube, $L=8$               & ball, $a=1/2$        & 180 & 1.3      & $5.0\times10^{4}$ \\
\addlinespace
Cylindrical & cylinder, $R=2$           & ball, $a=1/2$        & 200 & $1.3$ & $6.8\times10^{4}$ \\
            & cylinder, $R=2+\Delta$    & wedge$^{\dagger}$    & 200 & $1.3$ & $6.9\times10^{4}$ \\
\addlinespace
Spherical   & sphere, $R=4$             & ball, $a=1/2$        & 450 & 1.5      & $7.9\times10^{5}$ \\
\bottomrule
\end{tabular}
\caption{Geometries and numerical parameters. All lengths are in units of $d_{\rm LSS}$ and wavenumbers in units of $d_{\rm LSS}^{-1}$. All observer volumes $\mathcal{O}$ have volume $\pi/6$, with the cube having side $l=(\pi/6)^{1/3}$. $^{\dagger}$The wedge has $\rho_1=1$, $\rho_2=2$, $\Delta\theta=\arccos(7/8)\simeq0.505$ and $h\simeq0.691$. Both cylinders have length 8. Dirichlet conditions are imposed on the boundaries of $\mathcal{M}$. The observer basis is periodic for the cube, Dirichlet for the ball, and Dirichlet in $\rho$ and $z$ and periodic in $\theta$ for the wedge. $\Delta$ denotes the minimum separation between $\partial\mathcal{O}$ and $\partial\mathcal{M}$. In the no-boundary models, $\mathcal{O}$ is centred within $\mathcal{M}$ (on the axis for the cylinders); for the wedge, the wall is at $R=8$. $q_{\max}$ and $k_{\max}$ are the maximum retained observer and manifold wavenumbers, respectively, and $\tilde n$ is the number of observer modes. $q_{\max}$ is the largest value computed, near $D_{\rm KL}=1$; the full-range curves in \cref{fig:KLvsDelta} use $q_{\max}=140$ (cube), 150 (ball in box), 160 (ball in cylinder and wedge) and 350 (ball in sphere).}
\label{tab:setup}
\end{table}

\section{Results and Conclusions}
\label{sec:results}

\begin{figure}[h]
    \centering
    \includegraphics[width=0.9\linewidth]{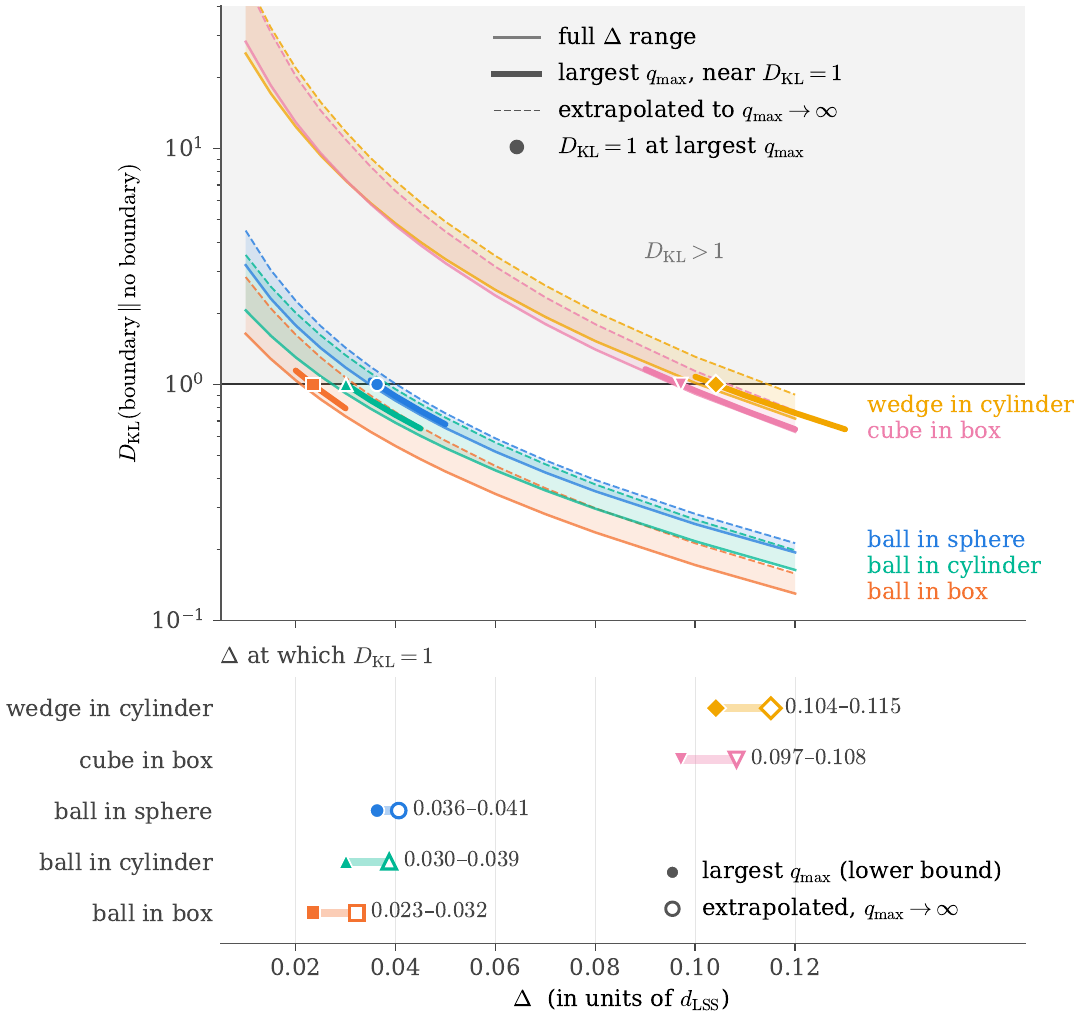}
    \caption{$\DKLboundnobound$ as a function of the gap $\Delta$ between the edge of the observer volume $\mathcal{O}$ and the Dirichlet boundary, in units of $d_{\rm LSS}$. Upper panel: thin solid lines show the full range of $\Delta$ at the largest $q_{\max}$ computed there, and thick segments the runs at the largest $q_{\max}$ near $D_{\rm KL}=1$ (\cref{tab:setup}); both are lower bounds on the converged values. Dashed lines show the extrapolation to $q_{\max}\to\infty$, assuming $D_{\rm KL}=D_\infty-c/q_{\max}$, with the shaded bands spanning the two results. All observer volumes $\mathcal{O}$ have the same volume as a ball of diameter $d_{\rm LSS}$, and the mean of the field over $\mathcal{O}$ is removed. The grey region indicates $D_{\rm KL}>1$. Lower panel: the gap $\Delta$ at which $D_{\rm KL}=1$, evaluated at the largest computed $q_{\max}$ (filled markers) and extrapolated to $q_{\max}\to\infty$ (open markers).}
    \label{fig:KLvsDelta}
\end{figure}

Our goal has been to establish whether one can detect the presence of a surface on which there are Dirichlet boundary conditions for (scalar) fields that determine cosmological observables when that surface extends beyond the observable universe.
In both models, the amplitudes of the Laplacian eigenmodes are independent, zero-mean Gaussian random
variables whose variances depend only on the eigenvalue of each mode.
To quantify detectability, we have calculated \DKLboundnobound, the KL divergence of the no-boundary model from the boundary model. When this KL divergence is small, the data will typically not favor the boundary model, even though the boundary is present. In this case, the two models are difficult to distinguish, and the boundary is likely to go undetected, resulting in a false negative.

We have done this analysis for a variety of simple geometries for the boundary surface---planar, cylindrical, and spherical.
For each geometry, we have used a spherical observer volume representing the ball bounded by the last scattering surface of cosmic microwave background photons---essentially, the volume of the observable universe.  
As discussed in \cite{COMPACT:2026nez} and above, determining \(\DKLboundnobound\) from this ball within the constant-time hypersurface at the time of last scattering accurately captures the information available in principle to a contemporary observer.

For the boundary model, we have placed the observer volume ``close'' to the appropriate Dirichlet boundary of the manifold and ensured that any other boundaries are far away. 
For the no-boundary model, we have not actually eliminated the boundary, but we have placed the observer volume far from it.
We have checked that our results are insensitive to moving the observer still farther away in the no-boundary model.

We plot $D_{KL}$ versus the separation between the outer boundary of the observer ball and the Dirichlet boundary surface of the Universe in  \cref{fig:KLvsDelta}. 
For a ball, $D_{\rm KL}(\Delta)$ falls rapidly as $\Delta$ increases from zero and drops below 1 at $\Delta_1\simeq0.023$--$0.036$ for all three boundary shapes; since $D_{\rm KL}$ still rises slowly with $q_{\max}$, these values are lower bounds. At equal resolution, curving the boundary around the observer increases $\Delta_1$ by only about 25\%.

Although the ball most accurately reflects the shape of the full observable universe, we would like to understand how the shape of realistic surveys might affect the detectability of boundary surfaces.
We have tested the dependence of $D_{\rm KL}(\Delta)$ on the geometry of the observer volume by comparing the ball with a cube near the flat boundary and with a wedge-shaped slice of a cylindrical annulus near the cylindrical boundary. All observer volumes have the same volume, $\pi/6$. Both alternative geometries allow the boundary to be detected from substantially larger distances: $\Delta_1\simeq0.10$ for both the cube and the wedge, compared with $\Delta_1\simeq0.02$--$0.03$ for the ball near the same boundaries (\cref{fig:KLvsDelta}). This difference reflects how much of the surface of the observer volume lies close to the boundary. For the cube and the wedge, an entire face lies at the distance $\Delta$ from the boundary, whereas the ball approaches the boundary only at a single point, so only a small part of its surface lies close to it. The wedge illustrates this dependence directly: halving its height or its opening angle reduces $D_{\rm KL}$ by a factor of two, to within 5\%. Despite the different shapes of their boundaries, the cube and the wedge give nearly the same $\Delta_1$. If instead the centres of the cube and the ball are placed at the same distance from the flat boundary, $D_{\rm KL}$ for the cube is about two thirds of that for the ball.

As discussed in detail in \cite{COMPACT:2026nfm}, $D_{KL}(\mathrm{\Delta})>1$ is a useful guidepost but not a robust criterion for detectability.
To establish actual detectability, even in this idealized case, we would need to specify both the false negative and false positive rates that we are willing to tolerate.

Nevertheless, we can confidently state that such Dirichlet boundary surfaces are detectable outside our observable volume of the Universe only if they are beyond our direct reach by at most a few percent of the diameter of the last scattering surface.

We conclude that boundary surfaces are likely to be reliably observable only if we are fortunate enough that one of them passes through the portion of the universe that we can directly observe or sit just beyond.

More generally, an ETW brane is one of several possible departures from the standard picture of a smooth, statistically isotropic boundary-less covering space, with other examples including non-trivial cosmic topology and extended objects such as domain walls and cosmic strings. All of these break statistical isotropy on large scales, and could therefore produce similar signatures in the CMB and large-scale structure, possibly including contributions to the observed large-angle anomalies~\cite{Schwarz:2015cma}. Quantifying to what extent these scenarios can be distinguished from one another, for instance using the same KL-divergence framework employed here, is one of the natural directions for future work.

Our analysis also opens several directions for connecting these observational considerations to the theoretical constructions that motivate ETW branes. A natural next step is to go beyond static Dirichlet boundaries and consider dynamical, expanding branes, such as those arising from the nucleation of bubbles of nothing~\cite{Witten:1981gj} or the transition to a Nothing phase~\cite{Adams:2005rb}, together with boundary conditions derived from specific microscopic constructions rather than imposed phenomenologically. Another is to incorporate the gravitational effects of the brane's tension, which would provide an additional, complementary observational signature. Finally, combining the detectability window found here with model-specific predictions for the location of such boundaries, for instance in scenarios where the universe nucleates bounded by an ETW brane~\cite{Hassfeld:2024ake}, would allow our results to be translated into observational constraints on those models.

\begin{acknowledgments}
This work made use of the High-Performance Computing Resource in the Core Facility for Advanced Research Computing at Case Western Reserve University and the facilities of the Ohio Supercomputing Center.
V.F.~ and M.C.~\ acknowledge support from the Simons Foundation.
G.D.S.,  D.P.M. and Y.A.~\ acknowledge support from  NASA ADAP grant 24-ADAP24-0018. 
D.P.M. and A.S.~\ acknowledges support by the Bulgarian National Science Fund programme ``VIHREN--2024'' project No. KP--06--DV/9/17.12.2024. 
A.N.\ is supported by the Richard S.\ Morrison Fellowship. 
Y.A.\ acknowledges support by the Spanish Research Agency (Agencia Estatal de Investigaci\'on)'s grant RYC2020-030193-I/AEI/10.13039/501100011033, by the European Social Fund (Fondo Social Europeo) through the Ram\'{o}n y Cajal programme within the State Plan for Scientific and Technical Research and Innovation (Plan Estatal de Investigaci\'on Cient\'ifica y T\'ecnica y de Innovaci\'on) 2017-2020, by the Spanish Research Agency through the grant IFT Centro de Excelencia Severo Ochoa No CEX2020-001007-S funded by MCIN/AEI/10.13039/501100011033, by the Spanish National Research Council (CSIC) through the Talent Attraction grant 20225AT025, and by the Spanish Research Agency's Consolidaci\'on Investigadora 2024 grant CNS2024-154430. 
A.T. is supported by the European Union's Horizon Europe research and innovation programme under the Marie Sk\l odowska-Curie grant agreement No. 101126636.
We have used A.I. to assist in searching for references outside our areas of primary expertise, verifying computations, proofreading, and preparing figures. 
\end{acknowledgments}

\bibliographystyle{utphys}
\bibliography{biblio,topology,COMPACT}

\end{document}